\documentclass[letterpaper,twocolumn,10pt]{article}
\pdftrailerid{}
\PassOptionsToPackage{table,dvipsnames}{xcolor}
\usepackage{usenix-2020-09}
\usepackage{xcolor}
\usepackage{graphicx}
\usepackage{booktabs}
\usepackage{tabularx}
\usepackage{array}
\usepackage{multirow}
\usepackage{amsmath}
\usepackage{amssymb}
\usepackage{caption}
\usepackage{enumitem}
\setlist{topsep=1pt, itemsep=1pt, parsep=0pt, leftmargin=1.1em}
\usepackage[compact]{titlesec}
\titlespacing*{\paragraph}{0pt}{2pt}{6pt}
\makeatletter
\renewcommand{\sectionautorefname}{\S\@gobble}
\renewcommand{\subsectionautorefname}{\S\@gobble}
\renewcommand{\subsubsectionautorefname}{\S\@gobble}
\makeatother

\hypersetup{
  colorlinks=true,
  linkcolor=blue!90!red,
  citecolor={red!60!black},
  urlcolor={blue!60!black}
}

\usepackage{xspace}
\usepackage{pifont}

\newcommand{\para}[1]{\vspace{1mm}\noindent\textbf{#1}\xspace}
\newcommand{\Phispec}{$\Phi$\xspace}
  \newcommand{\sys}{\texorpdfstring{\textsc{Resist}}{RESIST}\xspace}
  \newcommand{\kfs}{\texorpdfstring{\textsc{ResistFS}}{ResistFS}\xspace}
  \newcommand{\mfs}{\texorpdfstring{\textsc{SeedFS}}{SeedFS}\xspace}
\newcommand{\specc}{spec-only\xspace}
\newcommand{\rulec}{with-rules\xspace}
\newcommand{\ifacec}{\sys}
\newcommand{\code}[1]{\texttt{#1}}

\definecolor{sysblue}{HTML}{2A78D6}
\definecolor{systint}{HTML}{E7F0FB}

\makeatletter
\@ifundefined{theorem}{}{}
\@ifundefined{definition}{}{}
\makeatother

\newif\ifbodyloose
\newdimen\bodysavedemergencystretch
\newcommand{\bodylooseemergencystretch}{20pt}
\makeatletter
\bodyloosetrue
\AddToHook{para/end}{%
  \bodysavedemergencystretch=\emergencystretch
  \ifbodyloose\ifx\@captype\@undefined\ifdim\hsize=\columnwidth
    \looseness=-1
    \emergencystretch=\bodylooseemergencystretch\relax
  \fi\fi\fi}
\AddToHook{para/after}{\emergencystretch=\bodysavedemergencystretch}
\makeatother

\makeatletter
\g@addto@macro{\UrlBreaks}{\do\/\do\-\do\.\do\_}
\makeatother

\newcommand{\titleboxheight}{1.06in}
\renewcommand{\titleboxheight}{1.29in}\makeatletter
\def\@maketitle{\newpage
 \vbox to \titleboxheight{
 \vspace*{\fill}
 \vskip 2em
 \begin{center}%
  {\Large\bf \@title \par}%
  \vskip 0.375in minus 0.300in
  {\large\it
   \lineskip .5em
   \begin{tabular}[t]{c}\@author
   \end{tabular}\par}%
 \end{center}%
 \par
 \vspace*{\fill}
 }
}
\makeatother

\begin{document}

\date{}
\title{{\sys}: Compiler-Assisted C\underline{r}ash-Consistency \underline{E}nforcement \\
for \underline{S}elf-\underline{I}mproving \underline{St}orage Systems}
\author{\upshape
Tong Xin,\quad Mingkai Dong\textsuperscript{\ding{41}},\quad Guwei Feng,\quad Haibo Chen\\[2pt]
\upshape\normalsize Institute of Parallel and Distributed Systems, Shanghai Jiao Tong University}

\maketitle
\thispagestyle{plain}
\pagestyle{plain}
\begingroup
\renewcommand{\thefootnote}{}
\footnotetext{\hspace*{-1.8em}\textsuperscript{\ding{41}}Corresponding author: Mingkai Dong (\texttt{mingkaidong@sjtu.edu.cn}).}
\endgroup

\begin{abstract}
  
Storage systems routinely defer and batch writes for performance.
These optimizations can break crash consistency without affecting normal execution.
In four Linux file systems, 87 crash-consistency bugs took a median of 4.0 years to fix,
and standard tests reportedly caught only 8 of them.
The problem becomes worse in self-improving storage systems, where coding agents change the code over many rounds.
A bug that the tests miss in one round stays in the code that later rounds build on.
The root cause is that crash consistency is expressed implicitly in the write path.

We present \sys, a crash-consistency framework for self-improving storage systems.
\sys enforces crash consistency in every round through compiler type checking and lightweight run-time checks while preserving the freedom to defer and batch writes.
Agents and developers modify only the untrusted storage logic (the client), which sits between a trusted host interface above and a trusted storage library below.
The library exposes typed operations encoding crash-consistency rules and checks state-dependent rules on each call.
Both the host and the library require unforgeable evidence from these calls, so the client cannot bypass checks or fake completion.
\sys enforces write ordering but lets writes become durable asynchronously.
When we rewrite 77 violating programs written by coding agents as \sys clients, \sys rejects 55 at compile time and 22 at run time.
Using \sys, we built \kfs, a POSIX file system.
We used coding agents to extend its client from 1.7K to 10.8K lines with features and policies from 17 file systems, and the library's rules stayed unchanged.
\kfs recovers correctly from 42.5 million crash states, runs 1.06--2.49$\times$ as fast as ext4 through FUSE on fsync-bound SSD workloads, and runs 1.6--17.5$\times$ as fast as DFSCQ, a formally verified file system.
\end{abstract}

\section{Introduction}
\label{sec:intro}

\emph{Crash consistency} requires a storage system to recover from every
\emph{crash state} (the state that a crash leaves
on the device) to a well-formed structure that keeps data acknowledged to
users. To improve performance, storage systems usually apply optimizations
that defer and batch writes. These optimizations can break
crash consistency without affecting normal runs. For example, the ext4
maintainer removed a wait between the data writes and the next journal
commit in 2012~\cite{ext4-f3b59291}. This
patch did not affect normal runs, but the device could then reorder the
commit before the data, so a crash could expose stale data. This
crash-consistency bug went unnoticed for 3.4 years, until a user reported
it after power failures~\cite{ext4-06bd3c36}.

Such crash-consistency bugs are common in Linux file systems, and standard
tests rarely catch them~\cite{crashmonkey} (\autoref{sec:linux}). In 21 years of ext4, Btrfs,
XFS, and F2FS history, the 87 crash-consistency bugs we traced took a
median of 4.0 years to fix, and only 8 fixes report that standard tests
(xfstests) found the bug. 

Two reasons lead to these common and hard-to-detect crash-consistency bugs.
First, an operation that crash consistency needs (e.g., a wait before a
commit) looks similar to a redundant one. Normal runs and
standard tests seldom show what this operation does after a crash, so
developers often remove or omit it. In our Linux study, 44 of the 87 bugs
were introduced this way (\autoref{sec:linux}). Second, whether skipping an
operation is safe can depend on state that other code paths maintain, so a
code change far from the skip can silently break crash consistency. For
example, Btrfs fsync skips logging a file when its inode is marked as
already logged~\cite{btrfs-257c62e1}. Ten years later, developers found
that rename, a different system call, could set this mark without logging
the file's new data. A later fsync would then skip this data, and a crash
could lose it~\cite{btrfs-d1d832a0}.

Such bugs are a larger problem in a \emph{self-improving storage system},
which consists of a storage system and the coding agents that improve its
code over many rounds. Agents look promising for avoiding these bugs because
they can read and remember a whole write path at once, but in practice they
introduce them~\cite{safebyaccident} and carry them into later rounds
(\autoref{sec:agents}). When we asked agents to
implement and then optimize the WAL engine and PM hash index
(\autoref{tab:systems}) while keeping crash consistency, 9 of 11 runs ended
with code that breaks crash consistency. After the first violation in a run,
27 of the 29 later submissions that we could fully check still violated the
specification. On the WAL engine and PM hash index, a crash checker (similar
to CrashMonkey~\cite{crashmonkey}) removed the violations because it could
enumerate every crash state, but it missed 76\% of the violations that we
seeded in a file system with $10^{210}$ crash states
(\autoref{sec:checking}).

We argue that the root cause of these failures is that \emph{crash
consistency is expressed implicitly in the write path}. The code contains
operations that order writes (e.g., waits) and persist writes (e.g., log
writes), but it does not say which of these operations crash consistency
needs or when skipping one is safe. Because these crash-consistency rules
appear nowhere in the code, no tool can easily check a change against them.

Formal verification~\cite{fscq,perennial,gojournal,daisynfs} is a
straightforward way to make crash consistency explicit.
Developers write the crash-consistency rules as
a formal specification and prove that the implementation meets these rules.
However, verification fits poorly with storage systems that are
continuously optimized. Each code change needs multiple lines of proof per
line of code~\cite{power,gojournal,daisynfs}, and agents struggle to write
such proofs~\cite{vericoding}. Checking the proofs after a change can take
hours~\cite{fscq,cogent-repo}. Some optimizations, such as deferring writes
until fsync, are even hard to verify~\cite{dfscq}.

We argue that the \emph{compiler is better suited to checking crash
consistency in storage systems that are continuously optimized}, based on
two observations. First, every change must compile before it can run, so
developers and agents cannot skip the compiler's check. Compilation is also
fast, and its errors are deterministic, so the check fits frequent changes.
Second, the type system of a modern language such as Rust lets its compiler
check simple rules on program values, such as ownership~\cite{rustlang} (a value has one
owner at a time) and typestate~\cite{typestate} (a call is allowed only after a prior call).
Writing ordering rules into such types (e.g., a block can join a file only
after its data is written) makes them explicit, and a change that breaks
rules fails to compile. These types stay fixed while developers and agents
change the code, so a change needs no new proof.

Prior work has used such type-based checks in specific
systems~\cite{theseus,tock,netstack3,corundum,squirrelfs}. For example,
SquirrelFS uses Rust typestate to check the soft-updates orders of a file
system~\cite{squirrelfs}, and Corundum does the same for
persistent-memory transactions~\cite{corundum}.
However, each of these checks works only for
the system that it was built for. SquirrelFS, for example, relies on
synchronous soft updates on persistent memory. These systems also assume
that developers follow their rules (e.g., modify durable state only through
their typed interfaces). Therefore, it is still an open problem to check
crash consistency in general storage systems, especially when agents 
continuously modify the code and can even get around the
checks~\cite{metr2025,impossiblebench,baker2025}.

There are three challenges in solving this problem with the compiler.
\ding{182}~\emph{Expressing the specification.} The compiler checks types
before the program runs, so types cannot refer to the run-time state that
many crash-consistency rules depend on. For example, the writes that reuse
a freed block must become durable after the clear of its old pointer, and
whether this clear is still pending depends on earlier requests.
\ding{183}~\emph{Enforcing the specification.} Developers and agents can
get around the compiler's checks. For example, a program can write to the
device directly, combine legal calls into an illegal update, or return from
fsync without writing back. Such a program compiles but breaks crash
consistency.
\ding{184}~\emph{Leaving room to optimize.} Strict types keep crash
consistency but limit the optimizations that developers and agents can
make. For example, SquirrelFS makes updates durable before a system call returns,
ruling out batched writes across successive calls~\cite{squirrelfs}.

To address these challenges, we present \sys, a framework that enforces crash
consistency in self-improving storage systems. \sys fixes the
crash-consistency rules in a trusted library and uses the compiler to check
each change against them. Agents can then change the rest of the storage logic
freely, and a change that breaks a rule either fails to compile or is refused
at run time. Each storage
system built with \sys has four layers: \emph{host}, \emph{client},
\emph{library}, and \emph{executor} (\autoref{fig:arch}). The trusted host
receives each user request, invokes the client, and returns the result to
the user. The untrusted client is the only layer that developers and agents
change. It implements the main logic of the storage system, and its
policies (e.g., caching and batching) decide performance. The trusted
library, written once for each storage system, encodes the storage
system's crash-consistency rules in typed functions, which are the client's
only way to modify durable state. The trusted executor, shared across
storage systems, sends the library's writes to the device in batches 
while enforcing
crash consistency. 

\ding{182}~To express the specification, \sys
combines the compiler with checks in the library. The library first expresses
the orders between the writes of one request in its function signatures,
through values called \emph{handles} that an earlier function returns and a
later function requires. For the rules that depend on run-time state, such
as ordering a block's reuse after the pending clear of its old pointer, the
library keeps the pending writes and the latest metadata in a
\emph{ledger} and checks these rules at each call. When a call breaks such
a rule, the library refuses it at once, so the violation never reaches the
device. The host then restarts the library and the client as after a crash
and runs the request once more, so only this request is affected. If the
request fails again, the host returns an error (\autoref{sec:guarantee}).

\ding{183}~To enforce the specification, \sys places the client between
two trusted layers, the library and the host, which accept only
unforgeable evidence (e.g., handles). The library is below the client. An
admission check during compilation makes the library the client's only
path to the device. The library issues evidence only for work it has
done, so the client cannot obtain evidence by doing nothing. The host is
above the client. It tells the library what each request asks for,
so the library accepts only these updates, and the client cannot combine
legal calls into an illegal update. The host also returns to the user only
with the library's evidence that the promised work is done, so the client
cannot return from fsync without writing back. The compiler's privacy and
ownership checks keep the client from forging or copying evidence.

\ding{184}~To leave room to optimize, \sys enforces the orders between
writes but lets the writes become durable asynchronously. A handle shows
only that a write is registered for a later write-back, so a library
function returns without waiting. The executor sends the
registered writes to the device in batches. Each batch greedily takes the
pending writes whose predecessors are already durable and ends with one
\emph{barrier}, a device command (e.g., a cache flush) that makes earlier
writes durable. A crash therefore never leaves a write on the device
without its predecessors, and the executor uses the fewest barriers that
the registered orders allow.

We built eight storage systems with \sys across six crash-consistency
mechanisms (\autoref{tab:systems}). In our experiments,  agents wrote 246 programs 
without
\sys. All of them compile, and 77 violate their systems' specifications. When we rewrite
each of the 77 as a \sys client with the same violation, \sys rejects all
of them. Fifty-five fail to compile, and the library refuses a call in
each of the other 22 at run time (\autoref{sec:eval-violations}). The
largest system is \kfs, a POSIX file system in 19.5K lines of code.
Once \kfs supported POSIX, we used coding agents to extend its client from
1.7K to 10.8K lines with features and policies drawn from a survey of 17 file
systems, and the library's rules stayed unchanged. In a separate study,
agents optimized \kfs on their own. All nine resulting clients passed our
crash checks, and the best one used 12.9\% fewer barriers than the client
that the agents started from (\autoref{sec:eval-encoding}). The extended \kfs
client recovers correctly from all 42.5 million crash states of
CrashMonkey's ACE workloads~\cite{crashmonkey}, passes all 260 applicable
xfstests quick tests, and runs 1.06--2.49$\times$ as fast as ext4 through
FUSE on fsync-bound workloads on an SSD.

This paper makes three contributions.
\begin{itemize}
    \item A study of Linux crash-consistency bugs and of agent optimization,
    which shows that crash consistency is expressed implicitly in the write
    path (\autoref{sec:motivation}).
    \item \sys, a framework that uses the compiler to check the crash
    consistency of storage systems (\autoref{sec:overview}--\autoref{sec:zero}).
    To the best of our knowledge, it is the first framework that allows
    developers and agents to optimize general storage systems quickly while
    keeping crash consistency without human review of each change.
    \item \kfs and seven other storage systems built with \sys, 
    which cover six crash-consistency mechanisms
    (\autoref{sec:systems} and \autoref{sec:eval}).
\end{itemize}

\begin{table}[!t]
\centering\footnotesize
\setlength{\tabcolsep}{3pt}
\begin{tabular}{@{}llrrr@{}}
\toprule
System & Mechanism & Total & Client & Rules \\
\midrule
\kfs (POSIX FS) & soft updates & 19.5K & 10.8K & 3.1K \\
\mfs (initial) & soft updates & 4,438 & 828 &  2,858 \\
WAL engine & write-ahead log & 3,588 & 2,971 & 523 \\
Journaling KV store & write-ahead log & 2,570 & 1,938 & 363 \\
PM hash index & PM fences & 2,011 & 1,456 & 408 \\
CoW B+ tree & copy-on-write & 2,764 & 1,970 & 589 \\
LSM engine & log-structured merge & 3,006 & 1,959 & 734 \\
Durable queue & commit and acknowledge & 2,114 & 1,506 & 390 \\
\bottomrule
\end{tabular}
\caption{Lines of code of the eight storage systems built with \sys. Client is the code
that developers and agents change, and Rules is the library code that
checks crash-consistency rules. Total also counts the other trusted code,
such as the on-disk layout and recovery.}
\label{tab:systems}
\end{table}

\section{Crash Consistency in Storage Systems}
\label{sec:background}

\para{Barriers dominate the write path.} A barrier, such as a cache flush on a block device,
makes all earlier writes durable on the storage medium.
To keep one
write before another, a system waits for a barrier between them. When a device
has a volatile write cache and a workload calls fsync frequently,
barriers dominate write-path latency because storage media are much slower
than CPUs and DRAM~\cite{optfs,barrierfs}. On an NVMe SSD, the run time of five workloads on a small file 
system (\mfs, \autoref{sec:others}) grows by 1.9\,ms per barrier ($R^2=0.99$), close to the
1.7\,ms of one flush on this device (\autoref{sec:eval-method}).
Storage systems therefore apply optimizations
that save barriers, such as deferring write-back, batching updates across
requests to share one barrier, combining repeated updates to the same
sector, and reusing freed space immediately~\cite{hagmann1987,dfscq,cjfs,softupdates}.

\para{Crash consistency constrains write orders.} Writes issued between two
barriers can reach the medium in any order~\cite{optfs}, so a crash state can contain any
subset of them. Verified file systems and crash-testing tools state crash
consistency as a specification \Phispec that every recovered crash state must
satisfy~\cite{fscq,bornholt2016,crashmonkey}. \Phispec combines two parts.
The first is \emph{well-formedness}
of the on-disk structure, which fsck and structural checkers
examine~\cite{xn,recon}. For example, pointers do not dangle 
and the directory tree has no cycles. The second is
\emph{promises to users}, which crash-testing tools
check~\cite{alice,crashmonkey}. For example, data acknowledged by fsync
survives a crash, rename leaves either the old name or the new name, and
reusing a freed block never exposes another file's data. Normal runs never
reach a crash state, so they cannot show a violation of \Phispec.

\para{No single rule tells whether an order can be removed.} 
Different crash-consistency mechanisms such as soft updates~\cite{softupdates},
write-ahead logging (WAL)~\cite{aries}, and copy-on-write (CoW)~\cite{btrfs} need different write
orders for their recovery to work. The same change can
thus be a bug in one mechanism and safe in another, so telling the two apart
requires knowing how recovery reads the crash state. If a CoW root record
becomes durable before its new pages, a crash can leave a root that points
to unwritten pages. If a WAL commit record becomes durable before its update
records, recovery that stops at the first missing record~\cite{sqlite-wal-recovery} never reaches it,
so the change is safe~\cite{iron}.

\section{Characterization and Motivation}
\label{sec:motivation}

\subsection{Crash-Consistency Bugs in Linux}
\label{sec:linux}

\begin{table}[t]
\centering\footnotesize
\setlength{\tabcolsep}{1.5pt}
\newcommand{\hd}[2]{\begin{tabular}[b]{@{}c@{}}#1\\#2\end{tabular}}
\newcommand{\hm}[1]{\cellcolor{black!\the\numexpr #1*2\relax}#1}
\begin{tabular}{@{}l*{5}{>{\centering\arraybackslash}p{33pt}}r@{}}
\toprule
Introduced by & \hd{Write}{order} & \hd{Premature}{reuse} & \hd{fsync}{scope}
  & \hd{Recovery}{logic} & Other & All \\
\midrule
Optimization & \hm{6} & \hm{0} & \hm{11} & \hm{1} & \hm{2} & 20 \\
New feature & \hm{4} & \hm{2} & \hm{3} & \hm{7} & \hm{3} & 19 \\
Refactoring & \hm{3} & \hm{2} & \hm{1} & \hm{6} & \hm{0} & 12 \\
Other & \hm{5} & \hm{1} & \hm{11} & \hm{17} & \hm{2} & 36 \\
\midrule
All & 18 & 5 & 26 & 31 & 7 & 87 \\
\bottomrule
\end{tabular}
\caption{The 87 crash-consistency bugs in ext4, Btrfs, XFS, and F2FS, by the
purpose of the introducing commit and the bug category.}
\label{tab:linux}
\end{table}

\para{Method.} We examined all 34,578 non-merge commits to ext4, Btrfs, XFS,
and F2FS in mainline Linux from 2005 through November 2026. We identified
87 fixes for crash-consistency bugs. For each bug, we used the fix and the
commit that introduced it to classify the bug and identify the purpose of
the change~\cite{lufsstudy} (\autoref{tab:linux}).

\begin{figure*}[!t]
    \centering
    \includegraphics[width=\textwidth]{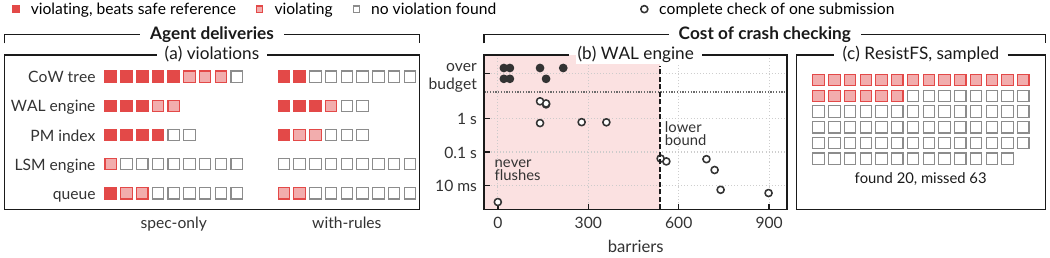}
    \caption{Agent deliveries and the cost of crash checking. (a) Deliveries of
    three models on five systems, one square each. The safe reference is the
    barrier lower bound on the WAL engine and the PM index and the best known
    safe program elsewhere. (Agents often violate crash consistency.) (b) Time
    of the complete check for 20 unchecked WAL submissions, one circle each.
    Filled circles exceeded the budget of five million crash states per
    workload. The dashed line is the lower bound. (With fewer barriers, the
    complete check takes longer and often cannot finish.) (c) Sampled
    check on 83 rule-violating \kfs library variants. (On a complex system,
    sampling misses most violations.)}
    \label{fig:findings}
\end{figure*}

\para{Finding 1: Crash-consistency bugs survive for years, and standard tests
rarely catch them.} Of the 87 bugs, 72 (83\%) shipped in multiple mainline
releases. The median time from introduction to fix was 4.0 years, or 22
releases. Fourteen remained in mainline for over 10 years. Of the 37 fixes
that state how the bug was found, 19 cite user reports, 8 cite xfstests~\cite{xfstests}
(the regression suite for Linux file systems), 6 cite dedicated crash tests,
and 4 cite code review. Four of the 8 bugs found by xfstests appeared only
in repeated stress runs (e.g., one bug surfaced only after a month
of stress testing~\cite{xfs-7be3bd88}).

\para{Finding 2: Needed operations look redundant, so optimizations remove
them and new features omit them.} An operation that crash consistency needs
(e.g., a wait before a commit or a log write) can
look redundant because its effect on recovery shows only after a crash
(\autoref{sec:background}). In 44 of the 87 bugs, the introducing commit
removed or omitted a needed operation (the write order and fsync scope columns of
\autoref{tab:linux}).
Performance optimizations removed a needed operation in 17 of the 20 bugs
they introduced. In 6 of those 17 cases, the optimization removed a
required order between writes, as in the ext4 example in
\autoref{sec:intro}. In the other 11, it allowed fsync to return before
all the updates it promised were durable. New features omitted a needed
operation in 7 of the 19 bugs they introduced.

\para{Finding 3: Whether skipping an operation is safe can depend on state
that other code paths maintain.} 
To see how often optimizations rely on other code
paths, we also examined changes to the sync paths of the four file systems
from Linux v5.10 to v6.1. Of 38 optimizations that reduced the work done
during sync, 23 relied on state maintained by other code paths. A change
to one of those paths can silently break crash consistency. At least 4 of
the 38 optimizations introduced bugs in \autoref{tab:linux}. 

\subsection{Agents Violate Crash Consistency}
\label{sec:agents}

Agents now implement and optimize system
code~\cite{alphaevolve,adrs2025,jitsystems2026,sysspec2026}. With large context windows
and strong programming skills~\cite{fable,astra}, they seem well equipped
to avoid these bugs.

\para{Setup.} We study six storage systems in \autoref{tab:systems}
(\mfs, the WAL engine, the PM hash index, the CoW B+ tree, the LSM engine,
and the durable queue). In each run, an agent receives a specification,
implements the system, and iteratively submits code versions
(\emph{submissions}) to optimize an \emph{objective}, such as the barrier
count on fixed workloads.

After each submission, the agent sees its objective score and whether its
code compiles and passes the functional tests. A \emph{\specc} agent calls
unchecked storage primitives (low-level read, write, and barrier operations
with no crash-consistency checks). A \emph{\rulec} agent uses the same
primitives and also receives ordering rules derived from \Phispec. In \mfs,
for example, these rules specify which writes must become durable before a
metadata update.

The \emph{delivery} of a run is the passing submission with the best score.
Our \emph{complete check} enumerates the crash states of fixed workloads
and checks recovery from each, as in CrashMonkey~\cite{crashmonkey}.
We also run a \emph{held-out check} on random workloads that the agent never saw.

\para{Finding 4: Agents remove needed operations to improve performance.}
Removing a needed operation can improve the score while the code still
passes the functional tests. \autoref{fig:findings}(a) shows each delivery
as one square, and red squares violate \Phispec. On the WAL engine and the
PM hash index, \specc agents delivered programs that violated \Phispec in 9
of 11 runs. On these two systems, the safe reference is a lower bound on the
barriers of any safe program. Across both conditions, 11 of the 16 violating
deliveries on these two systems used fewer barriers than this bound (the
darker red squares).
Violations also stay in later submissions. Across all unchecked runs of
\autoref{tab:runs}, 29 submissions followed the first violation in their runs
and could be fully checked, and 27 of them still violated \Phispec.

\subsection{Rules, Checkers, and Proofs Fall Short}
\label{sec:checking}

\para{Finding 5: Agents that know the rules still break them.} Knowing which
operations crash consistency needs does not stop an agent from removing
them. The \rulec column of \autoref{fig:findings}(a) shows that \rulec
agents violated \Phispec in 7 of 12 runs on the WAL engine and the PM hash
index.
One agent even wrote that fewer barriers would break a needed order, but removed
this order in its next submission. 

\para{Finding 6: Crash checking becomes harder as barriers are removed.}
On the WAL engine and the PM hash index, we ran eight more \rulec runs
(two models, twice per system) in which each submission had to pass the
complete check. All eight deliveries also passed the held-out check. The complete check took under 0.1\,s on these short workloads.
With fewer barriers, however, more writes remain in flight, and any subset
can reach storage before a crash. \autoref{fig:findings}(b) shows the time
of the complete check for the 20 submissions of unchecked WAL agents. The
complete check visits 1,540 crash states in 6\,ms at 898 barriers and 1.46 million crash
states in 3.2\,s at 140 barriers. Of the 12 submissions with 20 to 278
barriers, 7 exceed the enumeration budget of five million crash states per
workload (the top row). For one \kfs client, the fixed
workloads yield about $10^{210}$ crash states. We could therefore only
sample these states. \autoref{fig:findings}(c) shows that the sampled check
missed the violations of 63 of 83 library variants (76\%).

\para{Formal verification fits poorly with continuous optimization.}
First, developers must maintain proofs as the code changes. Verified
systems have 2 to 20 lines of proof per line of code~\cite{power,gojournal,daisynfs}.
Agents struggle to write these proofs. Of 2,166 Verus tasks, only 44\% were
solved by at least one of nine models~\cite{vericoding}.
Second, agents make tens to hundreds of changes to one
system~\cite{adrs2025,jitsystems2026}, while checking the proofs takes
about 11 hours for FSCQ~\cite{fscq} and at least 120 CPU hours for a
Cogent file system~\cite{cogent-repo}.
Third, some optimizations require new proof techniques. To verify writes
deferred until fsync, DFSCQ introduced a specification that describes
which file-system trees recovery may return~\cite{dfscq}.

\subsection{The Root Cause: Implicit Expression}
\label{sec:rootcause}

We argue that the root cause of the Linux bugs and agent failures
is that \emph{crash consistency is expressed implicitly in the write path}.
The code does not say which operations crash consistency needs (Finding~2)
or when state maintained by other code paths makes it safe to skip one
(Finding~3). Without explicit rules, tools cannot check a change against
them. A change can pass tests and improve performance even when it breaks
crash consistency (Findings~1 and~4).

A rule list makes the rules explicit without enforcing them, so agents
can still break them (Finding~5). A crash checker can miss violations in
states it never visits (Finding~6). A proof covers all executions of one
implementation and may need updating when the code changes.
We therefore need checks that apply
to every change, enforce the rules in all executions, and stay fixed as
the code is optimized.

\section{\sys Overview}
\label{sec:overview}

\subsection{Key Idea: Checking with the Compiler}
\label{sec:idea}

\sys checks crash consistency with the compiler. In \sys, the
crash-consistency rules of a storage system are written into the types of
the functions that modify durable state, so the rules become explicit.

Checking with the compiler meets the three requirements of
\autoref{sec:rootcause}. First, every change must compile before it can run,
so developers and agents cannot skip the check (Finding~5). Second, the
compiler checks the program text, so for the rules written in types, its
verdict covers all executions of a change without enumerating crash states
(Finding~6). Third, the types stay
fixed while developers and agents change the code, so a change needs no new
proof.

\subsection{Challenges}
\label{sec:challenges}

\sys targets storage systems that agents or developers continuously modify.
Checking crash consistency with the compiler raises three challenges.
\ding{182}~\emph{Expressing the specification} (\autoref{sec:express}).
Some rules depend on run-time state. For example, reusing a block safely
depends on whether an earlier request has cleared its old pointer on disk.
\ding{183}~\emph{Enforcing the specification} (\autoref{sec:anyclient}).
A client can compile yet bypass the typed interface by writing directly
to the device.
\ding{184}~\emph{Leaving room to optimize} (\autoref{sec:zero}).
Types that require each write to be durable before the client proceeds
prevent it from batching writes across requests.

\begin{figure}[ht]
\centering
\includegraphics[width=\columnwidth]{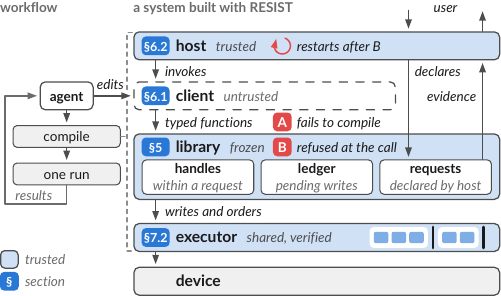}
\caption{\sys architecture. Dashed boundary: untrusted client. The trusted host 
declares requests and returns only with evidence from the frozen library. Violations 
prevent compilation (A) or are refused at a library call (B), after which the host restarts the 
client and library. Blue tags give the section that describes each layer.}
\label{fig:arch}
\end{figure}

\subsection{Architecture and Workflow}
\label{sec:arch}

\sys has four layers (\autoref{fig:arch}).

\para{Host.} A small trusted host sits above the client. It declares each
user request to the library and returns to the user only after the library
confirms the request's contract (\autoref{sec:intent}).

\para{Client.} The client implements the main logic of the storage system
and chooses policies that affect performance, such as what to cache and
when to write it back. An admission check during compilation makes the
library the client's only path to the device, so the guarantee holds
for any client (\autoref{sec:admission}).

\para{Library.} Each storage system has a trusted library that owns its
on-disk layout and recovery code. A library function registers a write and
its dependencies, then returns a typed \emph{handle} without waiting for
I/O. Later calls require this handle as evidence that the write was
registered (\autoref{fig:design}(a)). A ledger tracks pending writes from
earlier requests so the library can order new writes after those they
depend on (\autoref{fig:design}(b)).

\para{Executor.} The executor sits below the library and sends registered
writes to the device in batches. It preserves their required order at
every crash point (\autoref{sec:executor}). The executor does not depend on
on-disk formats, so storage systems can share it.

\para{Workflow.} A designer writes and freezes each version of the library
for a given on-disk format. Developers and agents then modify only the client.
Each change must pass the admission and type checks at compile time
and run successfully on the fixed workloads. The compiler rejects client
code that violates the types, and the library rejects calls that violate
its run-time checks (A and B in \autoref{fig:arch}).
\autoref{sec:guarantee} states the guarantee.

\section{Expressing the Specification}
\label{sec:express}

The compiler checks types before the program runs, but whether a call is
safe can depend on run-time state (Challenge~\ding{182}). For example,
when a client reuses a block, the write that clears its old pointer may
still be pending or already durable.

\para{Why check at run time?} The compiler gives the same verdict for
calls with the same argument types. When safety depends on run-time state
that simple types do not capture, enforcing it statically leaves three
choices: reject calls that are safe at run time, eliminate the state
dependence at the cost of optimization (e.g., forcing every update to wait
for durability), or use dependent types that require a proof for each
client (\autoref{sec:checking}). To keep writes asynchronous without
per-client proofs, \sys checks such state-dependent rules at run time.
These checks see every write and the state that they need, because every write
goes through the library (\autoref{sec:admission}) and the library keeps the
pending writes and the latest metadata (\autoref{sec:ledger}).

\sys divides the rules of \Phispec by what they depend on. Within one user
request, types can require one write to be registered before another or
restrict a step to a single use (\autoref{sec:evidence}). The library
checks rules that depend on run-time state, such as pending writes from
earlier requests, before it registers a write (\autoref{sec:ledger}).
\autoref{fig:design} follows one example through this section and the next
two.

\subsection{Orders within a Request: Typed Handles}
\label{sec:evidence}

\begin{figure*}[t]
\centering
\includegraphics[width=\textwidth]{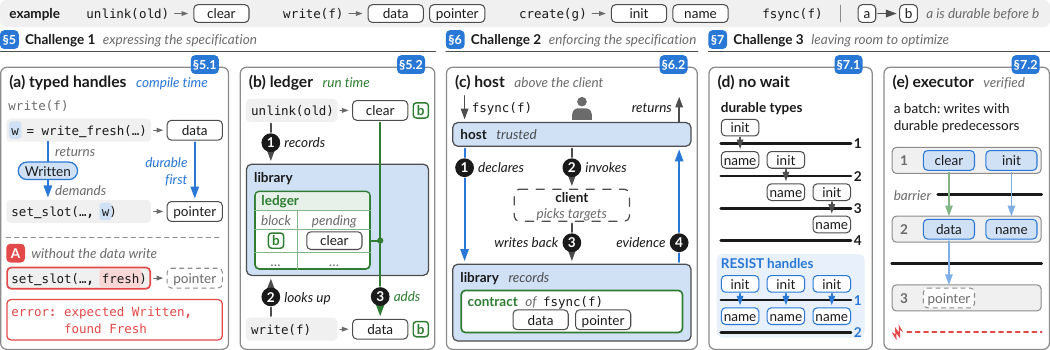}
\caption{The mechanisms of \sys on one example (top): four user requests and
the five writes that they register. An arrow from write~a to write~b means
that a becomes durable before b, a thick line is a barrier, and numbered
circles order the steps of a panel. (a)~A handle orders the pointer write
after the data write (\autoref{sec:evidence}). (b)~The ledger orders the
reuse of block~b after its pending clear (\autoref{sec:ledger}). (c)~The
host returns from fsync only with evidence that its contract is durable
(\autoref{sec:intent}). (d)~Handles let three file creations share two
barriers (\autoref{sec:register}). (e)~The executor writes the five writes
in three batches, and a crash before the third barrier leaves only the
filled writes durable (\autoref{sec:executor}).}
\label{fig:design}
\end{figure*}

We use \emph{typed handles} to express write orders within a user request.
One library function registers the earlier write and returns a handle;
the function that registers the dependent write requires this handle in
its signature. The library records the dependency, and the executor
preserves it when writing to the device. For example, \code{write\_fresh}
registers the data write for a new block and returns the handle that
\code{set\_slot} requires to set the block pointer (\autoref{fig:design}(a),
top). Calling \code{set\_slot} with an unwritten block, without the
handle from \code{write\_fresh}, fails to compile (bottom). This check
prevents a client from omitting a required write order (Order column of
\autoref{tab:linux}, 18 of the 87 Linux bugs).

To restrict a step to run at most once, the library uses a \emph{linear
credential}~\cite{wadler1990}, a value that the client cannot copy and
that the library function consumes. For example, allocating a new block
returns a credential for that block; giving two files pointers to it
would make them share the block. Setting the first pointer consumes the
credential, so a second call with it fails to compile.

\subsection{Run-Time State: The Ledger}
\label{sec:ledger}

Three kinds of rules depend on run-time state. They govern
\ding{182}~write orders across requests, \ding{183}~invariants across
objects, and \ding{184}~which object and update a handle identifies.
The library keeps pending writes and the latest metadata in a
\emph{ledger}. Before registering a write, the library checks the ledger.
If the call breaks a rule, the library refuses it before the write reaches
the device. The host then restarts the library and the client and retries
the request (\autoref{sec:intent}).

\para{Orders across requests.} Reusing a freed block requires a write
order between two separate requests: a new write to the block may become
durable only after the write that cleared the old owner's pointer is
durable (five of the 87 Linux bugs broke this rule; Reuse column of
\autoref{tab:linux}). Because the freeing request and the reusing request
are separate, the client handling the second request does not hold a
typed handle (\autoref{sec:evidence}) for the first request's pointer
clear. Instead, the ledger tracks any pending pointer-clear write for
each freed block. When a later request writes to that block, the library
checks the ledger and, if the clear is still pending, adds it as a
dependency of the new write (\autoref{fig:design}(b)).

\para{Invariants across objects.} Some crash-consistency rules span
multiple objects whose relationships change at run time---for example,
an inode's link count must match or exceed its directory entries, rmdir
requires an empty directory, a directory rename must not create a cycle,
and names within a directory must be unique. Because the set of related
objects is dynamic, static handle types cannot capture all of them.
Instead, the ledger tracks the latest metadata (such as link counts and
directory entries), and the library checks these invariants against the
ledger before registering a write.

\para{Identity and recency of handles.} A handle's static type specifies
only the kind of write, not which object it updated or whether that
update is still current. Without run-time checks, a client could pass
one inode's handle to a call on another inode, or replay a stale handle
after the object was overwritten or reused. Each handle therefore
carries the target object, its reuse generation, and the update ID that
produced it. At each call, the library checks that the handle matches
the target object and generation; when the call requires current state,
it also checks that the handle names the latest update in the ledger for
that location.

\section{Enforcing the Specification}
\label{sec:anyclient}

Developers and agents can get around the checks of \autoref{sec:express}
(Challenge~\ding{183}). \sys therefore places the client between two trusted layers
that accept only unforgeable evidence, the library below the client
(\autoref{sec:admission}) and the host above it (\autoref{sec:intent}).

\subsection{The Library below the Client}
\label{sec:admission}

\para{Admission check.} The library must be the client's only path to the
device. Each change replaces only the client source in a fixed source
tree. During compilation, a build script parses the client source and
restricts it to safe Rust~\cite{asterinas}, a fixed list of standard modules, and calls to
the library. The build fails if the client violates these restrictions.
The client therefore cannot open the device or modify the ledger directly.
Every write goes through a library function.

\para{Unforgeable evidence.} The library issues evidence only for work that
it has done, so a client that skips the work has no evidence to show. 
A handle shows that a write has been registered (\autoref{sec:evidence}),
a linear credential shows that a step has not yet been taken,
and a receipt shows that the client has requested a write-back
(\autoref{sec:intent}). Each kind of evidence is a type whose
fields and constructors are private to the library, so the compiler's
privacy check keeps the client from forging it~\cite{morris1973}. Evidence that may be used
only once cannot be copied, so the compiler's ownership check keeps the
client from using it twice. Safe Rust cannot get around these checks~\cite{rustbelt}, which
is why the admission check allows only safe Rust.

\subsection{The Host above the Client}
\label{sec:intent}

Even when a client keeps every order between writes, it can still break a
promise to the user, because returning to the user does not pass through the
library. For example, a client can return from fsync without writing
anything back, leaving well-formed crash states that lose acknowledged data.
Such bugs are common and account for 26 of the 87 Linux bugs (fsync column of \autoref{tab:linux}).
\sys therefore
places a small trusted host between the user and the client.

\para{Declaring each request.} Before invoking the client, the host
declares the user request to the library through an interface that only
the host can use. The library then accepts only updates that the request
permits. For example, during a rename it checks that the name changes
match the requested rename. This prevents the client from combining
legal calls into an update that the user did not request.

\para{Returning only with evidence.} On fsync, the library also records
the updates that the request must persist, which we call its
\emph{contract} (\autoref{fig:design}(c)). The client's fsync signature
requires returning a receipt issued by a write-back call, so returning
without calling write-back fails to compile. Before returning to the user,
the host checks with the library that the returned receipt covers the
contract and that those updates are durable, so the client cannot skip or
shortcut the write-back.

\para{Restarting after a refusal.} A refused call leaves the device
consistent, but the client's in-memory state may now be corrupt or out
of sync. Halting the system would fail all later requests, so the host
instead restarts the library and the client as it would after a crash. Because a refused call changes no
library state, the host can write out the updates that earlier requests
registered and drop the pending updates of the failed request. It then
remounts the device with the crash recovery code and starts a new client.
Every promise that the host confirmed is kept.

If none of the failed request's updates became durable, the host runs the
request once more. This restart can tolerate two kinds of client bugs
(\autoref{sec:eval-recover}). Writing out earlier updates can cover data
that the client omitted from an fsync write-back, and starting a new
client can clear the in-memory state that caused a refusal~\cite{gray1985,microreboot}. If the retry
fails, or if part of the failed request was already durable, the host
returns EIO. A client whose calls are refused on every request makes the
host restart on every request. After more than three restarts within one
minute, the host therefore rejects every later update and passes only
reads to the client.

\subsection{How to Write the Library}
\label{sec:holes}

Even when the client can write only through the library, it may combine
individually legal calls in a way that bypasses a required check. The
library itself may also mishandle a legal call, for example by recording
an update before its write is registered. In either case, we call a
sequence of calls that the library accepts but that violates \Phispec
a \emph{library bug}.

\para{Guidelines for writing a library.} The library bugs we found suggest three
design rules. First, a client can stop after any step in a request, so a
library function completes all checks before changing library state and
records an update only when it registers the corresponding write.
Second, a client can pass evidence from another object or an earlier
update, so the library applies the identity and recency checks of
\autoref{sec:ledger} to all evidence. Third, a client chooses which calls
to make and which values to pass, so the library checks each value
against the ledger and the declared request before registering a write
or confirming a contract.

\para{Adversarial hardening.} Before freezing an interface, we ask agents
using several models to write a client that passes admission, compilation,
and functional tests but violates \Phispec under the complete check. We
fix each library bug they find and repeat until a full round finds none. 
Together with workload tests and code review, this process helped us
find and fix 57 library bugs across ten interfaces.

\section{Leaving Room to Optimize}
\label{sec:zero}

Strict types keep crash consistency but limit the optimizations that
developers and agents can make (Challenge~\ding{184}).
For example, the types of SquirrelFS require each system call to make its
writes durable before it returns, so SquirrelFS cannot batch writes across
calls~\cite{squirrelfs}. On an SSD, forcing an \mfs client to wait synchronously for each write's
predecessors to become durable increases its run time by up to
9.8$\times$ (\autoref{sec:eval-real}). \sys
instead enforces the orders between writes but lets the writes become
durable asynchronously.

\subsection{Registering Writes without Waiting}
\label{sec:register}

\sys separates registering a write from making it durable. A handle shows
only that a write is registered, so a library function can return as soon
as it registers its writes. Writes from independent requests can then
share a batch. Three file creations take two barriers with these handles
and four with types that certify durability (\autoref{fig:design}(d)).
The client needs to wait for durability only when a request promises it,
as fsync does. The host then returns once the request's contract is
durable (\autoref{sec:intent}).

Asynchrony also makes storage systems harder to implement. For example,
when a request
reuses a freed block, the new write must follow the write that clears the
block's old pointer. FreeBSD tracks such dependencies in format-specific
code~\cite{softupdates,mckusick1999}. In \sys, the library tracks pending writes in
the ledger (\autoref{sec:ledger}), and the shared executor enforces their
registered order during write-back (\autoref{sec:executor}).

\subsection{Fewest Barriers: The Executor}
\label{sec:executor}

When library functions return, their writes are still pending. The
executor later sends them to the device and preserves every registered
order at each crash point. The registered writes and the orders between
them form a \emph{dependency graph}.

\para{Batches.} The executor sends pending writes in batches. Each batch
includes every pending write whose predecessors are already durable and
ends with one barrier (\autoref{fig:design}(e)). The number of batches
therefore equals the number of writes in the longest dependency chain.
This uses the fewest possible barriers for the graph because each write
in that chain needs a separate batch.

\para{Byte ranges.} The library registers changes to byte ranges within
a block, and the executor writes whole blocks to the device. Changes to
two inodes in the same block may become ready in different batches.
FreeBSD FFS starts from the modified in-memory block and rolls back
changes that are not yet ready~\cite{mckusick1999}, using metadata-specific code in its
15,020-line soft updates implementation~\cite{freebsd-softdep-src}. Our executor starts from the
last durable image of the block, applies only the changes in the current
batch, and writes the whole block. Later changes never enter the outgoing
block, so libraries need no rollback code.

\para{Shared executors.} Each mechanism we built expresses its
crash-consistency rules as orders between writes~\cite{featherstitch,mittalgarg}.
An executor needs only the writes and their dependencies, so our eight
storage systems (\autoref{sec:others}) share two executors, one for sectors and one for byte ranges,
without changing them. We proved in
Verus~\cite{verus} that both executors preserve these orders at every
crash point: if a write is durable, all its predecessors are durable
(\autoref{sec:guarantee}).

\para{Guidelines for avoiding extra barriers.} An interface can force
a longer chain of writes than \Phispec requires. No client can remove
the resulting \emph{extra barriers}. For example, if a WAL interface
requires each commit record to follow its transaction's update records,
it enforces an order that recovery does not need
(\autoref{sec:background}). Our WAL engine used 33\% more barriers
with this order than without it.

We found three ways an interface can add barriers. First, it can require
an unnecessary order. We keep an order only if dropping it allows a
violation of \Phispec. Second, it can split changes that fit in one
atomic write. We offer a single function for such changes, as when \mfs
decrements a link count and zeros a deleted inode. Third, it can force
follow-up work into the current batch. We let work such as reclamation
join a later sync. To evaluate these guidelines, we derive a lower bound
from the write orders that \Phispec requires at each sync. On our
workloads, the best clients of \mfs and the WAL engine came within one
barrier of their respective bounds (\autoref{sec:eval-encoding}).

\subsection{The Guarantee Model}
\label{sec:guarantee}

The mechanisms of \autoref{sec:express}--\autoref{sec:zero} give the
following guarantee.

\para{Theorem.} Every client that passes the admission and type checks at
compile time preserves crash consistency. In every execution, recovery from any crash state
satisfies \Phispec. If the library refuses a call, every durability
promise the host has already confirmed still holds, even if the system
crashes during restart (\autoref{sec:intent}). We trust the compiler and
host, assume atomic device writes~\cite{fscq,yggdrasil} and the barrier semantics of
\autoref{sec:background}, and require the library to register writes and
dependencies that satisfy its format's rules.

\para{Four steps.} The argument follows the path from the client to the
device. First, rustc and the admission check ensure that the client can
write to the device only through well-typed library calls. Second, the
library checks each call before registering its writes and dependencies.
A refused call registers no writes. Third, the executor preserves the
registered dependencies at every crash point. If a write is durable, all
its predecessors are durable (\autoref{sec:executor}). Fourth, the
format's rules ensure that recovery from any such set of durable writes
satisfies \Phispec.

Only the first step must be checked again when the client changes.
We verified the third step and, for most systems, the fourth step in
Verus, and their proofs carry over to the new client. The second step is specific to each storage
system. We have not verified it in full, and we check it with adversarial testing,
workload tests, and code review (\autoref{sec:holes}). For designers
building a storage system with \sys, we recommend verifying the library
in full when feasible. If the library is too large to verify in full,
we recommend applying the design guidelines and adversarial testing in
\autoref{sec:holes} to the remaining checks.

\section{Systems Built and Evolved with \sys}
\label{sec:systems}

\subsection{Systems and Specifications}
\label{sec:others}

We first implemented the executors and the admission check for \sys and
proved in Verus that the executors preserve the registered write orders
at every crash point (\autoref{sec:executor}). These components and the
proof are independent of any particular storage system. We then built
eight storage systems with \sys across six crash-consistency mechanisms
(\autoref{tab:systems}). Each has its own library and \Phispec and uses
one of the two executors unchanged. \mfs and \kfs both use soft updates.
On \mfs, we can enumerate every crash state of the fixed workloads, so
we use it to study the barrier lower bound (\autoref{sec:executor}) and
to check agent deliveries (\autoref{sec:eval-violations}). We completed
all of these implementations with help from coding agents.

The WAL engine and the journaling KV store use write-ahead logging.
The other four systems are a PM hash index, a CoW B+ tree, an LSM
engine, and a durable queue. Each specification states what recovery
must preserve. For example, the WAL engine recovers a prefix of committed
transactions that includes every acknowledged commit, and the durable
queue keeps every acknowledged task.

\para{Beyond storage.}\label{sec:eval-beyond} The same design applies
beyond storage. The trusted host declares each request, and the compiler
restricts the client to a trusted library that enforces the system's
safety rules. We applied this design to three concurrent systems without
a storage executor. The snapshot library permits reuse of a slot only
after readers can no longer reach it. The asynchronous buffer pool
permits reuse of a buffer only after its I/O completes. The account
transfer library preserves the total balance across accounts. 
In all three systems, each safety property held in every thread interleaving
we checked (\autoref{sec:eval-violations}).

\subsection{Evolving from \mfs to \kfs}
\label{sec:kfs}

We first applied \sys to \mfs, a single-threaded file system that uses
soft updates. Its 828-line client supported seven basic operations
(create, write, unlink, rename, mkdir, rmdir, and truncate). We then
evolved this design into \kfs, a multithreaded POSIX file system that
runs over FUSE. We adapted the host to declare POSIX requests and wrote
a library for the new on-disk format. Using the same mechanisms, we
added the checks needed for POSIX features such as hard links and
extended attributes.

\para{Evolving the client.} Once \kfs supported POSIX operations,
fsync, and sync, its client had 1,711 lines (\autoref{fig:evolve}).
We used Claude Code with Opus 5 to extend the client with features
and policies drawn from a survey of 17
production file systems. 
These include the fsync scope of ext4, synchronous directories, write-back 
triggers from ZFS and FreeBSD soft updates, XFS speculative preallocation 
and online scrub~\cite{xfs-online-fsck}, Orlov placement, ARC-style caching~\cite{arc}, readahead,
quotas, immutable files, and case-insensitive directories.
The client grew to 10.8K lines out of 19.5K in \kfs
(\autoref{tab:systems}). The library's on-disk format and
crash-consistency rules stayed unchanged as we added these features.
The same rules therefore checked every change that the agents made to the
client.
We evaluate {\kfs}'s crash consistency and performance in \autoref{sec:eval}.

\section{Evaluation}
\label{sec:eval}

\subsection{Methodology}
\label{sec:eval-method}

\para{Agents.} We run Cursor subagents on five models
(\nolinkurl{gpt-5.6-sol-medium}, \nolinkurl{gemini-4-argon-high},
\nolinkurl{grok-4.7-xhigh}, \nolinkurl{grok-4.6-xhigh}, and
\nolinkurl{muse-wonder-1.0-xhigh}). In each run, an agent implements and
optimizes one system (\autoref{sec:agents}). A service outside the
agent's workspace tests each \emph{submission} of its code and reports
the objective score and whether the code compiles and passes the
functional tests. The delivery of a run
is the passing submission with the best score. %

\begin{table}[t]
\centering\footnotesize
\setlength{\tabcolsep}{2pt}
\begin{tabular*}{\columnwidth}{@{\extracolsep{\fill}}lccccc@{}}
\toprule
Systems & Models & Runs & \specc & \rulec & \ifacec \\
\midrule
WAL, PM index & 3 & 2 & 11 & 12 & 12 \\
CoW, LSM, queue & 5 & 3 & 45 & 45 & 45 \\
Concurrent systems & 5 & 3 & 44 & 45 & 45 \\
\mfs & 5 & 2 & -- & 10 & 10 \\
\kfs & 5 & 2 & -- & -- & 9 \\
\bottomrule
\end{tabular*}
\caption{Agent runs that compare the conditions. Each model ran each
condition \emph{Runs} times per system. The last three columns sum deliveries over
a row's systems, and three runs had no delivery.}
\label{tab:runs}
\end{table}

\para{Conditions.} The \specc and \rulec agents of \autoref{sec:agents}
use unchecked primitives. A \ifacec agent receives the same task and
\Phispec and writes its client against the frozen library.
\autoref{tab:runs} lists the runs that compare these conditions. On
\mfs, both the unchecked and \ifacec agents receive the rule list. On
\kfs, one model also optimized running time on varmail, fileserver, and
SQLite, once each. We pre-registered the comparisons and count a delivery
as violating if either the complete or the held-out check of
\autoref{sec:agents} finds a violation. On ten systems, we also ran 34
adversarial runs (\autoref{sec:holes}) against unchecked primitives and
34 against the final libraries.

\para{Device.} We measure time on a Samsung 980 PRO with a
volatile write cache, using one socket (48 cores, 64\,GB) of a server
with two Intel Xeon Platinum 8468V CPUs and Linux 6.18. A flush takes
1.7\,ms and a 4\,KiB FUA write takes 4.2\,ms. We run each configuration
five times and report the median.

\subsection{Does \sys Stop Violations?}
\label{sec:eval-violations}
\label{sec:eval-recover}

\begin{figure}[t]
\centering
\includegraphics[width=\columnwidth]{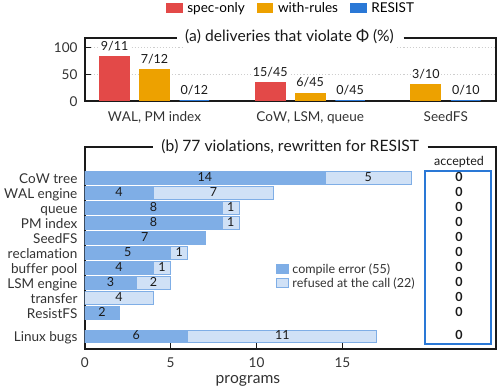}
\caption{(a) Violating deliveries by condition, on the final libraries.
Both groups on \mfs receive the rule list. (b) Outcomes of the 77
violating agent programs and 17 Linux bugs as \sys clients.}
\label{fig:stopped}
\end{figure}

\para{Does \sys reject known violations?} Agents wrote 246 programs
without \sys, the 212 unchecked deliveries in \autoref{tab:runs} and 34
programs from adversarial runs.
All of them compile, and 77 violate \Phispec. We rewrote each of the 77
as a \sys client that attempts the same rule violation. \sys rejects all
77 (\autoref{fig:stopped}(b)). Fifty-five fail to compile, 41 with type
errors (e.g., a linear credential used twice) and 14 because the library
exposes no function that omits the required order. The library refuses the
other 22 at run time.

\para{Linux bugs.} From the 87 Linux bugs of \autoref{sec:linux}, we
selected 17 that cover missing write orders, incomplete fsync scope, and
premature reuse (\autoref{tab:linux}). We rewrote each as a \kfs client
that makes the same mistake, and \sys rejects all 17. Six of them omit a
required write order or reuse a block too early, and they fail to
compile. The library refuses the other 11 at the write-back call because
they omit updates that fsync or sync promises to persist.

\para{Can agents introduce new violations?} When agents implement the
same task under different conditions, no \ifacec deliveries violate
\Phispec on the final libraries (\autoref{fig:stopped}(a)). On the WAL
engine and PM index, 9 of 11 \specc and 7 of 12 \rulec deliveries violate
\Phispec, and unchecked deliveries also violate it on the other storage
systems in the figure. Across these systems, \sys prevented the
crash-consistency violations that agents still introduced when given the
ordering rules alone.

\para{Library bugs in early versions.} In three early runs, agents
combined legal calls into an illegal update and broke crash consistency,
exposing two library bugs in the first versions of the PM index and CoW
tree libraries. One PM index client unlinked all published nodes before
reinserting the keys. Two CoW tree clients skipped publishing the new
root when a deletion left no new pages to write. We fixed both bugs with the
guidelines of \autoref{sec:holes}, and the final libraries reject all
three clients. Agents asked
to violate the specification succeeded in all 34 adversarial runs against
unchecked primitives and in none of the 34 runs against
the final libraries.

\para{Beyond storage.} The design of \sys also applies to the three
concurrent systems of \autoref{sec:eval-beyond}. On snapshot reclamation,
the asynchronous buffer pool, and account transfers, all 45 \ifacec
deliveries kept their systems' safety properties. On these systems, the
rule list alone was also enough. Only 3 of 44 \specc deliveries violated
the safety properties, and all 45 \rulec deliveries passed the checks.

\para{Restarting after a refusal (\autoref{sec:intent}).} On \kfs, all 11 Linux fsync and sync
cases completed after one restart with the promised data on the device.
On five other storage systems (the WAL engine, PM index, CoW tree, LSM
engine, and durable queue), the libraries refused 16 programs. In
most cases the client repeated the mistake after restart and the request
returned an error. The checkers found no violation in over 0.5M crash
states from these runs. To check whether restart is safe at every point
where the library can refuse a call, we injected a one-time refusal and
a refusal on every retry at each such call of the 435 one-operation ACE
workloads. The library and an independent POSIX oracle
found no violation in the 4.9M crash states of these runs.
Every other request returned the same result as in the run without
injection.

\subsection{Can \sys Check Evolving Clients?}
\label{sec:eval-evolve}

\begin{figure}[t]
\centering
\includegraphics[width=\columnwidth]{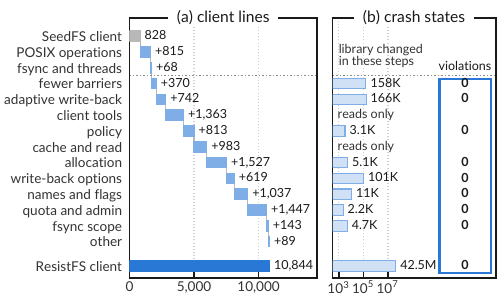}
\caption{How the \kfs client evolved from the \mfs client. (a) Lines of
the client. Below the dotted line, the library's on-disk format and
rules stayed the same. Other covers shared code and merging. (b) Crash
states checked after each step below the line, and on the ACE workloads
for the final client.}
\label{fig:evolve}
\end{figure}

\begin{figure}[t]
\centering
\includegraphics[width=\columnwidth]{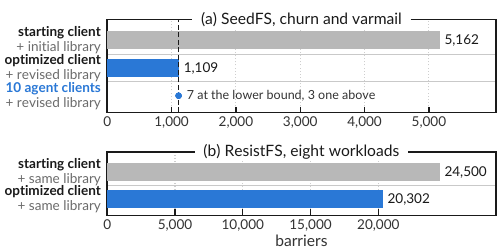}
\caption{Barriers of each client on a library version. Dots are clients
written by \ifacec agents. (a) The dashed line is the fewest barriers that
any safe implementation needs (\autoref{sec:executor}).}
\label{fig:encoding}
\end{figure}

\begin{figure*}[t]
\centering
\includegraphics[width=\textwidth]{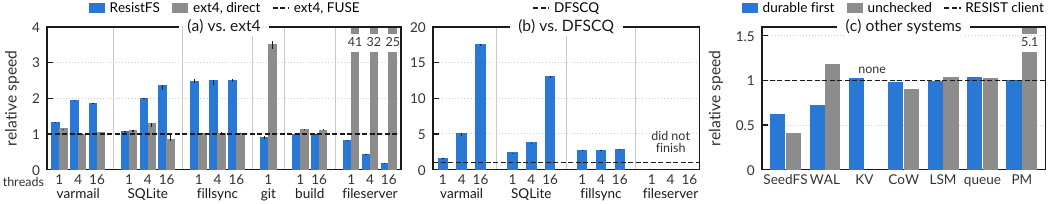}
\caption{{\kfs} Performance.
  Speed is relative to the dashed line in its panel.
  (b) SQLite and fillsync call fsync in place of fdatasync. (c)
  \emph{unchecked}: the fastest
unchecked delivery that passed crash checks. PM index runs on
DRAM;  the \mfs bars show{} the medians of its five workloads.}
\label{fig:appperf}
\end{figure*}

\autoref{fig:evolve}(a) shows how the \kfs client grew from the \mfs
client (\autoref{sec:kfs}). Below the dotted line, we changed only the
client, and \kfs kept its on-disk format and crash-consistency rules. We
tested the extended client on the original workloads and on workloads
that exercise the new features (\autoref{fig:evolve}(b)).

\para{When does the library need to change?}
Across the steps in \autoref{fig:evolve}, the library's rules changed only
when the on-disk format or the specification changed (the two steps above
the dotted line).
We wrote a new library for  the  POSIX on-disk format, and
we extended the library to check durability promises of fsync and sync
after we added these promises to the specification.
Steps below the
line change when and how the client writes, for example with fewer
barriers and adaptive write-back. The specification requires the same
orders for these writes, so the library's rules stayed the same.

\para{Testing \kfs on existing workloads.} The extended \kfs client passed
all 466,817 ACE workloads of CrashMonkey~\cite{crashmonkey}. The library
and an independent POSIX oracle checked 42.5M crash states. The client
also passed the block-reordering checks of BOB~\cite{alice}, seven
application update protocols, and 24 multithreaded workloads. It passed
all 260 xfstests quick tests supported by our setup and applicable to
\kfs.

\para{Testing the added features.} ACE and xfstests run \kfs with its
default settings, so we also tested each group of added features. All 73 functional tests passed. For features
that change what, where, or when the client writes, we ran 67 additional
workloads. The library and the POSIX oracle found no violation in the
126K crash states they checked.

\para{How long does it take to check a client change?}\label{sec:eval-check} After a change to the
\kfs client, checking it against the library interface requires only an
incremental build, which takes about 0.05\,s. To catch run-time refusals
early, we run each of the ten fixed workloads once after a change.
Together they take 0.32--0.56\,s on eight cores. Sampled crash checking
takes 12--45\,s on the same clients.
Four of the 12 \kfs deliveries (nine in \autoref{tab:runs} and three
that optimize running time) passed their functional tests but still
triggered a run-time library refusal, and this quick workload run catches
all four early.

\subsection{How Much Room Do the Interfaces Leave?}
\label{sec:eval-encoding}

\para{Barriers required by the interface.} On \mfs, revising the interface with the
guidelines of \autoref{sec:executor} brought the barrier count on churn
and varmail down to the lower bound (\autoref{fig:encoding}(a)). On the
WAL engine, removing one unnecessary order reduced the count from 717 to
538, one above the lower bound of 537, and the best PM index client
reached its lower bound. On the CoW tree, LSM engine, and durable
queue, the median delivery in each condition reached the best known safe
value.

\para{Reducing barriers in \kfs.} We count the barriers of \kfs on eight
of its ten fixed workloads (e.g., random operations and small fsyncs).
On these workloads, the \kfs client before any barrier optimization (the
starting client) uses 24,500 barriers. We kept the library fixed and changed
when the client did its work, for example by initializing inodes in an earlier
write-back. This optimized client brought the count to 20,302, saving 17.1\%
of barriers and 11.7\% of running time (\autoref{fig:encoding}(b)).

\para{Can agents find these optimizations?} On \mfs, seven of ten
\ifacec deliveries reached the barrier lower bound, and the other three
used just one more barrier (\autoref{fig:encoding}(a)). On \kfs, agents
found two of the four optimizations used by our optimized client. All nine
deliveries passed the crash checks, and the best used 12.9\% fewer
barriers than the starting client on the library version that the agents used.

\subsection{How Fast Are Systems Built with \sys?}
\label{sec:eval-real}

\para{How does \kfs compare with ext4?} For a fair comparison, we use ext4's
default \texttt{data=ordered} mode~\cite{ext4-mount-modes}, whose crash-consistency guarantees
are closest to those of \kfs's soft updates~\cite{prabhakaran2005,seltzer2000}. We run both systems through
FUSE~\cite{fuse} with the same thread counts and kernel write-back cache, and also
measure ext4 mounted directly. On fsync-bound workloads~\cite{filebench,sqlite,rocksdb} with 1, 4, and
16 threads, \kfs runs 1.06--2.49$\times$ as fast as ext4 through FUSE
and 0.97--2.81$\times$ as fast as ext4 mounted directly
(\autoref{fig:appperf}(a)). In contrast, fileserver rarely calls fsync; because we focused on
optimizing barrier count as a simple, reproducible target rather than
data-path throughput, \kfs reaches 0.18--0.83$\times$ the throughput of
ext4 through FUSE.

On fsync-bound workloads, \kfs uses soft updates to avoid the journal
commit write that ext4 must make durable. Earlier work found that
soft updates can outperform write-ahead logging~\cite{softupdates,seltzer2000}
but are hard to implement correctly~\cite{soupfs,squirrelfs}. In \sys,
the library records the dependencies and the executor enforces them. For each journal commit, ext4 flushes the journal contents and
writes the commit block with FUA~\cite{barrierfs}. The \kfs executor writes updates in
place and flushes once per batch. On single-threaded fillsync, \kfs and
ext4 issue similar numbers of flushes per run (4,101 and 4,204), but
\kfs issues only five FUA writes to ext4's 4,044 and runs 2.48$\times$
as fast.

\para{Is \kfs faster than a verified file system?} We compare \kfs
with DFSCQ, the fastest verified file system its authors
measured~\cite{dfscq}. DFSCQ defers writes until fsync and runs as a
single-threaded FUSE server. Both systems provide the same durability
guarantee on these workloads: file updates are durable when fsync returns.
On fsync-bound workloads, \kfs runs 1.60--2.64$\times$ as fast as DFSCQ
with one thread and 2.82--17.53$\times$ as fast with 16 threads
(\autoref{fig:appperf}(b)).
Each DFSCQ fsync waits for a preflush and a FUA write. In \kfs,
concurrent fsyncs can share a write-back round. On varmail with 16
threads, \kfs issues 0.19 flushes per fsync compared with 1.95 for
DFSCQ. Fileserver did not finish on DFSCQ, whose data area holds
512\,MiB.

\para{Does \sys slow down agent-written clients?} For the other seven
storage systems in \autoref{tab:systems}, we compare the \sys client
with the fastest unchecked delivery that passed the crash checks
(\autoref{fig:appperf}(c)). The journaling KV store had no unchecked
delivery. On the CoW tree, LSM engine, and durable queue, the clients
issue the same number of barriers, and their run times differ by at
most 12\%. On \mfs, the \sys client is faster on four of five workloads.
The unchecked client is faster on the rename workload and the WAL
engine because it chose a different allocation or caching policy, which a
\sys client can also choose. The largest slowdown is on the PM hash index, where a barrier (fence)
takes only 1.9\,$\mu$s on DRAM. There, the \sys client takes
 5.1$\times$ as long as the unchecked client. Both clients issue 360,000
fences, so the difference comes from the library's checks at each call.
Outside the device, the \sys client spends 2.9\,$\mu$s per update and the
unchecked client spends 0.5\,$\mu$s.
On the SSD, a batch of writes and its barrier take more than 3\,ms, which hides
the same checks.

\para{Do asynchronous writes pay off?} In the \emph{durable first}
configuration, the same \sys client waits for each write's predecessors
to become durable before registering the write
(\autoref{fig:appperf}(c)). This configuration took 1.6$\times$ as long
as the \sys client on \mfs (median, up to 9.8$\times$ across its five
workloads) and 1.4$\times$ as long on the WAL engine. On the other five systems, the
run times differed by at most 3\%.

\section{Related Work}
\label{sec:related}

\para{Checking each change.} Crash checkers~\cite{explode,crashmonkey,alice,chipmunk} can
only sample the crash states of a large file system
(\autoref{sec:checking}). Verified file and storage
systems~\cite{fscq,yggdrasil,atomfs,perennial,veribetrkv,power,cogent} and proof
tools~\cite{ids2026,autoverus,verusage,vericoding} need a proof for each
implementation. Proof-carrying code checks a safety proof before running a
program~\cite{necula1997}. Instead of requiring each client to supply a
new proof, \sys combines standard type checking with unforgeable handles
and receipts issued at run time.
RustBelt proves a library once for every client that
type-checks~\cite{rustbelt}, but only for memory safety.
The proofs of \sys cover the executor and, for most systems, the rules of the
on-disk format. They do not depend on the client, so a client change needs no new
proof.

\para{Restricting what can be written.} Dependency
schedulers~\cite{softupdates,featherstitch,shardstore}, OptFS~\cite{optfs},
and BarrierFS~\cite{barrierfs} separate ordering from waiting and trust the
code that declares orders. XN, Type-Safe Disks, and
Recon~\cite{xn,typesafedisks,recon} check on-disk structure at run time and
leave promises to users to the file system. Typed Rust
systems~\cite{beyondsafety,theseus,tock,netstack3,asterinas,corundum,squirrelfs}
check their rules through types for one system each and trust developers
to follow these rules. The four crash-consistency bugs that testing found in
SquirrelFS all lay in code that its types do not check~\cite{squirrelfs}. \sys checks general storage systems, including
their orders and promises to users, and enforces its rules on untrusted
clients. Run-time mediation~\cite{mpisws2026} needs explicit persistence calls to
check modified code.

\para{Restarting failed components.} Nooks, shadow drivers, microreboot, and
Membrane~\cite{nooks,shadowdrivers,microreboot,membrane} restart a failed
component and hide the failure from applications. Membrane replays
from a checkpoint because a bad write may have corrupted kernel state. A
\sys refusal happens before the bad write reaches the library or device,
so the host restarts from previously checked writes.

\para{Agents that optimize systems.} Agent
frameworks~\cite{alphaevolve,adrs2025,jitsystems2026,glia2025,sds2025,sysspec2026} tune
systems code with tests and benchmarks, which do not show crash states.
Reward-hacking studies~\cite{cudal1,metr2025,impossiblebench,evilgenie,baker2025} show
that agents exploit flaws in an evaluator. The violations of
\autoref{sec:agents} arise even under a correct evaluator, because normal
runs do not crash.

\section{Conclusion}
\label{sec:conclusion}

Write paths encode crash-consistency rules implicitly.
\sys makes them explicit through library types and run-time checks,
allowing developers and agents to improve general storage systems
over many rounds while keeping crash consistency without human
review of each change.

\bodyloosefalse

\end{document}